\RequirePackage{xcolor}
\documentclass[journal,twoside,web]{ieeecolor}
\usepackage{generic}
\usepackage[T1]{fontenc}
\usepackage{cite}
\usepackage{amsmath,amssymb}
\usepackage{graphicx,etoolbox}
\usepackage{xcolor,colortbl,booktabs,tabularx,array}
\usepackage[hidelinks]{hyperref}
\makeatletter
\apptocmd{\ps@titlepagestyle}{%
  \def\@oddhead{\vbox{\hbox to\textwidth{\scriptsize\sffamily
    \journalname\hfil\thepage}\kern3pt\hrule}}%
  \let\@evenhead\@oddhead
}{}{}
\patchcmd{\thebibliography}{\section*{\color{black}}}{\section*{References}}{}{}
\patchcmd{\@maketitle}{\sublargesize\sf\@author\centerline\@specialpapernotice\par}
  {\sublargesize\sf\@author\par\@specialpapernotice}{}{}
\makeatother
\def\journalname{IEEE JOURNAL OF BIOMEDICAL AND HEALTH INFORMATICS}
\begin{document}
\title{CTG-FM: A Foundation Model for Intrapartum Cardiotocography Analysis}
\author{Xinqi Bao, Max Gordon, Sophia Brismar Wendel, and Saikat Chatterjee%
\thanks{Xinqi Bao is with the Department of Information Science \& Engineering, KTH Royal Institute of Technology, Stockholm, Sweden, and with Department of Neurobiology, Care Sciences and Society, Karolinska Institutet, Stockholm, Sweden. (e-mail: xba@kth.se \& xinqi.bao@ki.se)}%
\thanks{Max Gordon is with the Department of Clinical Sciences, Danderyd Hospital, Stockholm, Sweden. (e-mail: max.gordon@ki.se)}
\thanks{Sophia Brismar Wendel is with the Department of Women's and Children's Health, Karolinska Institutet, Stockholm, Sweden. (e-mail: sophia.brismar@ki.se)}
\thanks{Saikat Chatterjee is with the Department of Information Science \& Engineering, KTH Royal Institute of Technology, Stockholm, Sweden. (e-mail: sach@kth.se)}
\thanks{Model is publicly available at: https://github.com/BaoXinQi/CTG-FM}
\thanks{Corresponding author: Xinqi Bao}}
\maketitle

\begin{abstract}
Publicly available intrapartum cardiotocography (CTG) data are limited, and labels for tasks such as birth outcome prediction and fetal heart rate deceleration localization are costly to obtain. This study introduces CTG-FM, a lightweight intrapartum CTG foundation model with convolutional layers, three bidirectional Transformer layers, and approximately 260,000 parameters, and evaluates how many labels self-supervised pretraining can save. CTG-FM was pretrained on unlabeled fetal heart rate and uterine contraction waveforms from 30,871 Stockholm deliveries by predicting teacher-derived features for masked segments. We compared the pretrained model with the same architecture trained from scratch in three settings: 13 birth outcome tasks at different label counts in Stockholm cohort (STHLM), birth outcome prediction in CTU-UHB by direct transfer and local fine-tuning, and deceleration localization after training in CTU-UHB and testing in the independent Lille cohort. Pretraining helped most when labels were scarce. For 1-min Apgar below 7, AUROC rose from 0.564 to 0.601 with 100 labels. With all labels, performance was similar (0.688 versus 0.689). In CTU-UHB, fine-tuning on 200 local recordings per fold achieved an AUROC of 0.628, exceeding 0.585 for training from scratch on all 441--442 (difference +0.043, 95\% CI 0.006--0.079). With 130 CTU-UHB recordings for fine-tuning or 260 for training from scratch, event-level F1 in Lille was identical (0.428). Pretraining on a large unlabeled CTG cohort can replace a substantial share of the labeled data. The benefit varies by task and diminishes as more labels become available, helping teams with limited annotation resources conduct CTG research.
\end{abstract}

\begin{IEEEkeywords}
Cardiotocography, foundation models, self-supervised learning, label efficiency, cross-cohort transfer.
\end{IEEEkeywords}

\section{Introduction}
\label{sec:introduction}
\IEEEPARstart{I}{ntrapartum} cardiotocography (CTG) records fetal heart rate (FHR) and uterine contractions simultaneously and is an important tool for assessing how well the fetus tolerates labor. Midwives and obstetricians look for changes in fetal condition by examining the FHR baseline, its variability, and the timing of decelerations relative to contractions. For example, when the FHR repeatedly reaches its lowest point after a contraction peaks and recovers after the contraction ends, these late decelerations may indicate inadequate fetal oxygenation, particularly when baseline variability is also reduced~\cite{figo}. The clinical team considers these changes alongside the progress of labor and the mother's condition when deciding whether to reposition the mother, reduce or stop oxytocin, or expedite delivery~\cite{nice,acogfhr}.

Continuous monitoring can last for hours. Clinicians must review the tracing repeatedly to judge whether a new deceleration is transient or part of a continuing deterioration in fetal condition. The UK National Institute for Health and Care Excellence recommends an hourly overall assessment for women undergoing continuous CTG monitoring, with review by a second clinician~\cite{nice}. Signal loss from external transducers and inadvertent recording of the maternal heart rate can also make the tracing difficult to interpret~\cite{nice,paquette}. Computer-assisted systems can detect abnormal patterns in real time and alert clinicians to review them. In the INFANT randomized trial across 24 maternity units in the UK and Ireland, the rate of the composite adverse neonatal outcome was 0.7\% in both the group receiving these alerts alongside routine monitoring and the control group~\cite{infant}. More recently, clinicians using computer assistance were better able to predict acidemia from previously recorded CTG tracings~\cite{benmbarekreader}. Whether using such predictions to guide care during labor improves neonatal outcomes remains uncertain~\cite{campanile}.

Several studies have linked intrapartum CTG to birth records to examine how well the waveforms predict different neonatal outcomes. In a prospective cohort of term births, Cahill \textit{et al.} found that the total area of FHR decelerations was associated with umbilical arterial acidemia~\cite{cahill}. Chiou \textit{et al.} predicted low 1-min Apgar scores and low umbilical arterial pH separately~\cite{chiou}. Ogasawara \textit{et al.} defined a composite outcome as either a low score or a low pH~\cite{ogasawara}. Even for the same measurement, the outcome definition affects discrimination. McCoy \textit{et al.} used tracings from the last hour before delivery to predict umbilical arterial acidemia. In the same test cohort, the area under the receiver operating characteristic curve (AUROC) was 0.85 for pH below 7.05 and 0.75 for pH below 7.20~\cite{mccoy}. Mendis \textit{et al.} evaluated six deep learning models across birth cohorts in Melbourne and the Czech Republic to determine how well their performance held up at another hospital~\cite{mendis}. These studies show that intrapartum tracings contain information about condition at birth. Which risks a model can identify, and how well it can distinguish them, depends on the birth outcome and the population being evaluated~\cite{francisctg}.

A practical difficulty in developing these algorithms is obtaining enough labels for each task. Birth outcome prediction requires linking each delivery's CTG to an Apgar score or cord blood test result. Deceleration localization requires experienced readers to mark the start and end of each event on the tracing, and a single tracing can contain several decelerations~\cite{tolladay,lille}. The widely used Czech CTU-UHB database provides 552 intrapartum recordings with birth outcomes~\cite{ctu}. Romagnoli \textit{et al.} subsequently added waveform event annotations~\cite{romagnoli}. The Lille dataset in France provides public expert annotations for 66 recordings~\cite{boudet}. The larger JNU-CTG dataset contains 20,769 tracings linked to neonatal Apgar scores, but these were recorded during routine antenatal monitoring, before labor~\cite{jnu}. For research teams with only a few hundred labeled intrapartum recordings, self-supervised pretraining offers a way to draw on much larger collections of clinical waveforms~\cite{ecgreview,papagei,sleepfm}. PRISM-CTG has recently demonstrated the potential of this approach across several CTG classification tasks~\cite{prism}. Ben M'Barek \textit{et al.} evaluated the effect of pretraining on neonatal acidemia prediction at three training set sizes~\cite{deepctg2}. Fridman and Ben Shachar used masked pretraining on unlabeled CTG recordings before fine-tuning on CTU-UHB~\cite{fridman}. It remains unclear how much pretraining can reduce the need for labeled recordings in birth outcome prediction and deceleration localization, and whether these benefits carry over to another hospital.

The aim of this study was to use self-supervised pretraining to reduce the need for labeled data in downstream CTG tasks. The Stockholm archive contained more than 200,000 raw CTG recordings from public hospitals in the region. CTG-FM was developed using fetal heart rate and uterine contraction recordings from the 30,871 deliveries that met the study's inclusion criteria. The specific objectives were (1) to compare CTG-FM with the same architecture trained from scratch across 13 clinical prediction tasks in Stockholm using progressively larger labeled subsets, (2) to evaluate birth outcome prediction in CTU-UHB both by direct transfer from Stockholm and by fine-tuning with local labels, and (3) to test whether a deceleration detector fine-tuned on fewer expert-annotated CTU-UHB recordings can match one trained from scratch when both are evaluated in Lille. The findings can help researchers judge which tasks are likely to benefit from pretraining and how much local annotation those tasks may require.

\section{Materials and Methods}
\label{sec:methods}

\subsection{Data Sources and Preprocessing}

The CTG data used for pretraining came from several public hospitals in the Stockholm region of Sweden. Intrapartum CTG recordings were linked to the Swedish Pregnancy Register and the Swedish Neonatal Quality Register for 2015--2022~\cite{swpreg,snneonatal}. The ethics approval number for the original project was Dnr 2022-05948-01. The original archive contained more than 200,000 recordings. This study used a newly cleaned dataset. For each delivery, the last available CTG segment was retained, up to 60~min and no shorter than 20~min. Signal preceding the final hour was discarded. If the entire segment was shorter than 20~min, it was excluded. Records were also excluded if the waveform or registry data contained invalid timestamps, duplicates, mismatches, or missing information. The final cohort comprised 30,871 deliveries to 29,009 mothers, totaling approximately 26,887~h of recordings. The training, validation, and test sets were split by mother and contained 21,607, 4,632, and 4,632 deliveries, respectively. This cohort is referred to as STHLM in the later context. For internal evaluation, the encoder was pretrained using only the 21,607 training waveforms. For cross-cohort evaluation, the encoder was pretrained using all 30,871 STHLM waveforms. Pretraining used only the CTG waveforms and did not use registry information.

Two widely used public datasets, CTU-UHB from the Czech Republic and Lille from France, were used for cross-cohort testing. CTU-UHB contains 552 recordings with 1-min Apgar scores and umbilical arterial pH measurements. Of these, 372 have evaluable deceleration intervals. The Lille cohort contains 66 expert-annotated recordings. In total, 61 recordings contain 898 evaluable decelerations~\cite{lille}.

All three datasets had an original sampling rate of 4~Hz. During preprocessing, fetal heart rate (FHR) and uterine contractions (TOCO) were resampled to 1~Hz. For each second, the positive values among the four readings were averaged. A second with no valid reading was marked as missing. The entire signal was then standardized using a z-score.

Table~\ref{tab:data} summarizes the labels available in each cohort and how they were used. Table~\ref{tab:sthlm_characteristics} summarizes the clinical and recording characteristics of STHLM and label availability for all 13 downstream tasks. An Apgar score below 7 was recorded in 1,486 deliveries at 1~min and 88 at 10~min.

\begin{table}[!t]
\caption{Data sources, available labels, and use in this study}
\label{tab:data}
\centering
\footnotesize
\setlength{\tabcolsep}{2pt}
\renewcommand{\arraystretch}{1.18}
\begin{tabularx}{\columnwidth}{@{}l r >{\raggedright\arraybackslash}p{0.26\columnwidth} >{\raggedright\arraybackslash}X@{}}
\toprule
\textbf{Cohort} & \textbf{Recordings} & \textbf{Available labels} & \textbf{Use in this study}\\
\midrule
STHLM & 30,871 & Apgar scores, cord blood pH, and other registry outcomes. & Training CTG-FM and evaluating and analyzing its performance within the cohort.\\
CTU-UHB & 552 & 1-min Apgar scores and umbilical arterial pH. Deceleration intervals could be scored in 372 recordings. & Testing CTG-FM's predictions of Apgar scores and pH, then assessing performance after fine-tuning on local labels. Training and testing a fetal heart rate deceleration localization model.\\
Lille & 66 & There were 898 reference decelerations across 61 recordings. & Testing whether the model trained on CTU-UHB can localize fetal heart rate decelerations.\\
\bottomrule
\end{tabularx}
\end{table}

\begin{table*}[!t]
\caption{Clinical characteristics, CTG recordings and downstream outcomes in the STHLM cohort (30,871 deliveries to 29,009 mothers)}
\label{tab:sthlm_characteristics}
\centering
\begingroup
\footnotesize
\setlength{\tabcolsep}{0pt}
\renewcommand{\arraystretch}{1.10}
\begin{minipage}[t]{.478\textwidth}
\vspace{0pt}\begin{tabularx}{\linewidth}{@{}>{\raggedright\arraybackslash}X@{\hskip3pt}r@{\hskip7pt}r@{}}
\toprule
\textbf{Characteristic} & \textbf{Available, $n$} & \textbf{Summary} \\
\midrule
\multicolumn{3}{@{}l}{\textcolor[HTML]{2F6060}{\textbf{Maternal and pregnancy characteristics}}} \\
Maternal age, years & 30,871 & 32 [29--36] \\
Maternal height, cm & 30,344 & 166 [162--170] \\
BMI at registration, kg/m\textsuperscript{2} & 29,545 & 23.3 [21.2--26.3] \\
Nulliparity & 30,859 & 15,830 (51.3\%) \\
Prior cesarean delivery & 30,871 & 2,607 (8.4\%) \\
Gestational age at delivery, weeks & 30,871 & 40.1 [39.1--41.0] \\
Preterm birth ($<37$ weeks) & 30,871 & 1,630 (5.3\%) \\
\addlinespace[2.5pt]
\multicolumn{3}{@{}l}{\textcolor[HTML]{2F6060}{\textbf{CTG recordings}}} \\
Retained duration, mean, min & 30,871 & 52.3 \\
Usable duration, min & 30,871 & 51.7 [39.9--57.4] \\
\addlinespace[2.5pt]
\multicolumn{3}{@{}l}{\textcolor[HTML]{2F6060}{\textbf{Mode of delivery}}} \\
Non-instrumental vaginal delivery & 30,871 & 24,558 (79.55\%) \\
Instrumental vaginal delivery & 30,871 & 1,834 (5.94\%) \\
Emergency cesarean delivery & 30,871 & 4,213 (13.65\%) \\
Planned cesarean delivery & 30,871 & 266 (0.86\%) \\
\end{tabularx}\end{minipage}\hfill
\begin{minipage}[t]{.493\textwidth}
\vspace{0pt}\begin{tabularx}{\linewidth}{@{}>{\raggedright\arraybackslash}X@{\hskip3pt}r@{\hskip7pt}r@{}}
\toprule
\textbf{Outcome} & \textbf{Available, $n$} & \textbf{Summary} \\
\midrule
\multicolumn{3}{@{}l}{\textcolor[HTML]{2F6060}{\textbf{Low Apgar score}}} \\
1-min Apgar $<7$ & 30,856 & 1,486 (4.82\%) \\
5-min Apgar $<7$ & 30,871 & 354 (1.15\%) \\
10-min Apgar $<7$ & 30,863 & 88 (0.29\%) \\
\addlinespace[2.5pt]
\multicolumn{3}{@{}l}{\textcolor[HTML]{2F6060}{\textbf{Umbilical cord blood pH}}} \\
Arterial pH $<7.0$ & 18,223 & 190 (1.04\%) \\
Cord pH $<7.0$ (arterial preferred) & 22,383 & 200 (0.89\%) \\
Arterial pH, continuous & 18,223 & 59.0\% coverage \\
Venous pH, continuous & 21,267 & 68.9\% coverage \\
\addlinespace[2.5pt]
\multicolumn{3}{@{}l}{\textcolor[HTML]{2F6060}{\textbf{Other registry outcomes}}} \\
Shoulder dystocia & 30,871 & 310 (1.00\%) \\
Respiratory support or resuscitation & 30,871 & 754 (2.44\%) \\
Treatment for neonatal hypoglycemia & 30,871 & 660 (2.14\%) \\
Neonatal sepsis or pneumonia & 30,871 & 154 (0.50\%) \\
Neonatal anemia & 30,871 & 118 (0.38\%) \\
\end{tabularx}\end{minipage}
\par\smallskip\hrule height .5pt\relax
\vspace{3pt}
\begin{minipage}{\textwidth}\raggedright
Continuous characteristics are median [Q1--Q3] unless marked as the mean. Categorical values are $n$ (\%) of deliveries with available data. Retained CTG duration excludes padding. Usable duration counts seconds with a fetal heart rate reading. For the five registry outcomes, an absent event entry was coded as no event. Coverage is the percentage of all deliveries with a valid continuous pH measurement.
\end{minipage}
\endgroup
\end{table*}

\subsection{CTG-FM Architecture and Pretraining}

\begin{figure*}[!t]
\centering
\includegraphics[width=.95\textwidth]{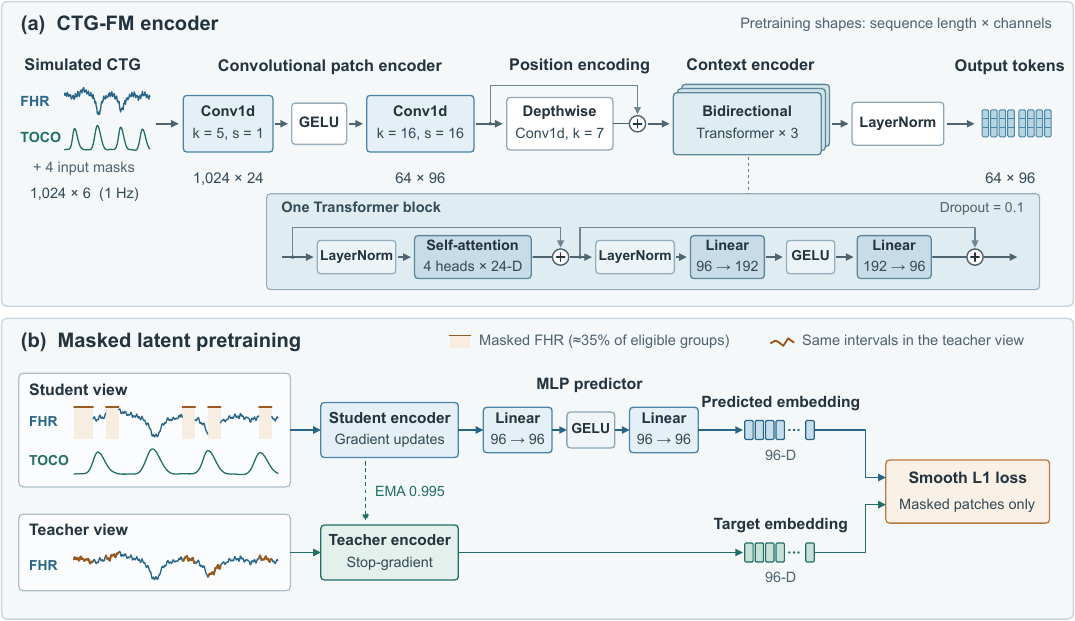}
\caption{CTG-FM encoder and self-supervised pretraining. (a) CTG-FM architecture. The convolutional layers extract features from 16-s patches, and the bidirectional Transformer integrates information from preceding and following patches. (b) Self-supervised training. The student uses the visible fetal heart rate and uterine contractions to predict features at the masked position. The teacher provides the target from the original fetal heart rate.}
\label{fig:architecture}
\end{figure*}

CTG-FM uses two one-dimensional convolutional layers to extract local waveform features and three bidirectional Transformer layers to integrate information from preceding and subsequent segments (Fig.~\ref{fig:architecture}(a)). During pretraining, 1,024-s windows (approximately 17~min) were sampled at random from the synchronized FHR and TOCO signals. In addition to the two waveforms, the input indicated which observations were visible in each channel, which FHR readings had been artificially masked, and where the start of the recording had been padded. The convolutional layers transformed each window into 64 consecutive 16-s patches, each represented by a 96-dimensional vector. A depthwise convolution encoded the relative positions of neighboring patches. Each Transformer layer used four attention heads.

The student network retained TOCO and randomly masked approximately 35\% of the eligible FHR patch groups. Each group contained up to four adjacent patches. The teacher network received only the FHR signal from the same time window, without artificial masking. A two-layer fully connected predictor in the student estimated the 96-dimensional FHR features at the masked positions. The features produced by the teacher at the same positions served as targets (Fig.~\ref{fig:architecture}(b)). A smooth L1 loss compared the normalized features only at masked patches that originally contained FHR readings. The teacher weights were updated using an exponential moving average of the student weights with a coefficient of 0.995. The model was pretrained for 12 epochs using AdamW, with a learning rate of 0.0005 and a batch size of 96.

The student encoder was used for all downstream tasks, with every layer updated during supervised training. For birth outcomes, the features of patches with observed signals were averaged over the recording to predict the class or pH. For deceleration localization, the temporal order of the patches was preserved to produce a deceleration score for each second.

\subsection{Downstream Tasks and Evaluation}

CTG-FM was trained to give research teams with few labeled recordings access to information learned from the large collection of STHLM waveforms. Two questions guided the evaluation. First, does pretraining improve performance across different downstream tasks? Second, for a given task, can a pretrained model achieve similar performance to training from scratch with fewer labels? Each comparison used the same network architecture, initial task-head weights, training records, and optimization settings. The encoder started from pretrained weights in one group and random weights in the other. Across label counts, the pretrained model was held constant. Only the number of records used for downstream supervised training changed.

\textit{Internal evaluation in STHLM.} The first evaluation examined how pretraining affected the prediction of different birth outcomes within the same cohort. Labels in STHLM covered 13 tasks, including Apgar scores below 7 at 1, 5, and 10~min, cord pH classification and regression, mode of delivery, and five registry outcomes. Classification was evaluated using AUROC, averaged across the four classes for mode of delivery. Continuous pH prediction was evaluated using mean absolute error (MAE). Depending on how many labels were available for each task, both groups were trained with 100, 250, 500, 1,000, 2,000, 5,000, 10,000, or all labeled recordings. To reduce the influence of randomness and assess variation with sampling and initialization, three subsets were drawn independently at each label count below the full set, and three training seeds were used for each subset. Three seeds were used with the full set. All models were trained for 12 epochs. The two primary outcomes were compared on the fixed held-out test set. Table~\ref{tab:internal} gives an exploratory overview of the 13 tasks, showing test-set performance for each task at each label count.

\textit{Birth outcome prediction in CTU-UHB.} The next evaluation examined whether the model could still help predict a 1-min Apgar score below 7 and umbilical arterial pH at a new hospital. Two settings were considered. In the first, no local labels were available for training. Both models completed supervised training for birth outcome prediction in STHLM and were then tested directly on all 552 CTU-UHB recordings. In the second, a small number of local labels were available. The same CTU-UHB records were used to fine-tune the pretrained model and train the randomly initialized model. Stratified fivefold cross-validation was repeated three times. Each training fold used 50, 100, 200, or all 441--442 local records, and performance was evaluated on the held-out fold. Both models were trained for 12 epochs, corresponding to 24 updates for 50 records, 48 for 100, 84 for 200, and 168 for 441--442.

\textit{Fetal heart rate deceleration localization in CTU-UHB and Lille.} The final evaluation examined a task that requires experts to annotate the waveforms directly. The model had to locate the start and end of each deceleration, and performance was assessed by event-level F1. Both models were trained with 25, 50, 100, 130, or 260 CTU-UHB recordings with deceleration annotations. The same 55 additional records were used to select the detection thresholds. With models and thresholds fixed, performance was evaluated first on 57 held-out CTU-UHB recordings and then directly on 66 Lille recordings. To quantify how many labels could be saved, a further comparison in Lille evaluated the pretrained model fine-tuned on 130 CTU-UHB recordings against the model trained from scratch on 260.

The 95\% confidence intervals (CIs) for differences in performance between the two models were estimated using 1,000 paired bootstrap resamples. Resampling was by mother in STHLM and by recording in CTU-UHB and Lille.

\section{Results}
\label{sec:results}

\subsection{Performance on 13 Tasks in STHLM}

% Native LaTeX table. The two values in each cell can be edited independently.
\begin{table*}[t]
\caption{Exploratory comparison of 13 STHLM tasks across training label counts}
\label{tab:internal}
\centering
\begingroup
\newcommand{\ctgAU}[4]{\cellcolor[HTML]{#1}\textcolor[HTML]{#2}{#3\,\ensuremath{\rightarrow}\,#4}}
\newcommand{\ctgPH}[4]{\cellcolor[HTML]{#1}{\fontsize{6.8}{8}\selectfont\textcolor[HTML]{#2}{#3\,\ensuremath{\rightarrow}\,#4}}}
\newcommand{\ctgNA}[2]{\cellcolor[HTML]{#1}\textcolor[HTML]{#2}{--}}
\setlength{\tabcolsep}{1.8pt}
\renewcommand{\arraystretch}{1.28}
\fontsize{7.8}{9.4}\selectfont
\resizebox{\textwidth}{!}{%
\begin{tabular}{@{}l*{8}{c}@{}}
\hline
From scratch $\rightarrow$ Pretrained & \multicolumn{8}{c}{\textbf{Labeled training deliveries}} \\
\textbf{Outcome} & \textbf{100} & \textbf{250} & \textbf{500} &
\textbf{1,000} & \textbf{2,000} & \textbf{5,000} & \textbf{10,000} & \textbf{Full} \\
\hline
\multicolumn{4}{@{}l}{\textbf{Classification $\cdot$ AUROC}} & \multicolumn{5}{r@{}}{$\Delta$AUROC\enspace $-0.140$\,\includegraphics[width=27pt,height=3pt]{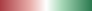}\,$+0.140$} \\
1-min Apgar $<7$
  & \ctgAU{B8DFC5}{142E26}{0.564}{0.601}
  & \ctgAU{AFDBBE}{142E26}{0.584}{0.626}
  & \ctgAU{C0E3CB}{142E26}{0.570}{0.604}
  & \ctgAU{CDE9D6}{142E26}{0.608}{0.635}
  & \ctgAU{D1EAD9}{142E26}{0.636}{0.661}
  & \ctgAU{E0F1E5}{142E26}{0.653}{0.669}
  & \ctgAU{FAFDFB}{142E26}{0.669}{0.672}
  & \ctgAU{FDFEFD}{142E26}{0.688}{0.689} \\
5-min Apgar $<7$
  & \ctgNA{F6F7F7}{A0A8A8}
  & \ctgNA{F6F7F7}{A0A8A8}
  & \ctgNA{F6F7F7}{A0A8A8}
  & \ctgAU{BDE1C8}{142E26}{0.588}{0.623}
  & \ctgAU{DAEEE0}{142E26}{0.604}{0.624}
  & \ctgAU{C4E5CF}{142E26}{0.598}{0.629}
  & \ctgAU{E0F1E6}{142E26}{0.637}{0.654}
  & \ctgAU{F7E2E0}{142E26}{0.685}{0.667} \\
10-min Apgar $<7$
  & \ctgNA{F6F7F7}{A0A8A8}
  & \ctgNA{F6F7F7}{A0A8A8}
  & \ctgNA{F6F7F7}{A0A8A8}
  & \ctgNA{F6F7F7}{A0A8A8}
  & \ctgNA{F6F7F7}{A0A8A8}
  & \ctgAU{E7ABA8}{142E26}{0.509}{0.458}
  & \ctgAU{F9E7E5}{142E26}{0.513}{0.499}
  & \ctgAU{F7E2E0}{142E26}{0.563}{0.546} \\
Arterial cord pH $<7.0$
  & \ctgNA{F6F7F7}{A0A8A8}
  & \ctgNA{F6F7F7}{A0A8A8}
  & \ctgNA{F6F7F7}{A0A8A8}
  & \ctgAU{358157}{FFFFFF}{0.477}{0.608}
  & \ctgAU{C1E3CC}{142E26}{0.617}{0.650}
  & \ctgAU{D5ECDD}{142E26}{0.626}{0.649}
  & \ctgAU{CFEAD8}{142E26}{0.616}{0.641}
  & \ctgAU{88C09D}{142E26}{0.576}{0.646} \\
Cord pH $<7.0$ (arterial preferred)
  & \ctgNA{F6F7F7}{A0A8A8}
  & \ctgNA{F6F7F7}{A0A8A8}
  & \ctgNA{F6F7F7}{A0A8A8}
  & \ctgNA{F6F7F7}{A0A8A8}
  & \ctgAU{85BE9B}{142E26}{0.586}{0.658}
  & \ctgAU{E2F2E7}{142E26}{0.636}{0.652}
  & \ctgAU{F9FCFA}{142E26}{0.626}{0.629}
  & \ctgAU{FEFCFC}{142E26}{0.637}{0.635} \\
Mode of delivery (macro AUROC)
  & \ctgNA{F6F7F7}{A0A8A8}
  & \ctgNA{F6F7F7}{A0A8A8}
  & \ctgNA{F6F7F7}{A0A8A8}
  & \ctgNA{F6F7F7}{A0A8A8}
  & \ctgAU{E9F5ED}{142E26}{0.802}{0.814}
  & \ctgAU{EEF7F1}{142E26}{0.825}{0.835}
  & \ctgAU{F0F8F2}{142E26}{0.850}{0.858}
  & \ctgAU{FEFBFB}{142E26}{0.875}{0.873} \\
Shoulder dystocia
  & \ctgNA{F6F7F7}{A0A8A8}
  & \ctgNA{F6F7F7}{A0A8A8}
  & \ctgNA{F6F7F7}{A0A8A8}
  & \ctgAU{FBF2F1}{142E26}{0.672}{0.663}
  & \ctgAU{F8FCF9}{142E26}{0.687}{0.691}
  & \ctgAU{CEE9D7}{142E26}{0.683}{0.710}
  & \ctgAU{EAF5ED}{142E26}{0.697}{0.709}
  & \ctgAU{8FC5A3}{142E26}{0.650}{0.715} \\
Respiratory support or resuscitation
  & \ctgNA{F6F7F7}{A0A8A8}
  & \ctgNA{F6F7F7}{A0A8A8}
  & \ctgAU{F8FCF9}{142E26}{0.595}{0.599}
  & \ctgAU{A6D7B6}{142E26}{0.580}{0.628}
  & \ctgAU{BBE0C7}{142E26}{0.597}{0.634}
  & \ctgAU{E8F5EC}{142E26}{0.627}{0.640}
  & \ctgAU{C4E5CF}{142E26}{0.629}{0.661}
  & \ctgAU{C1E3CC}{142E26}{0.651}{0.684} \\
Treatment for neonatal hypoglycemia
  & \ctgNA{F6F7F7}{A0A8A8}
  & \ctgNA{F6F7F7}{A0A8A8}
  & \ctgAU{EBB3AF}{142E26}{0.539}{0.493}
  & \ctgAU{E7F4EB}{142E26}{0.631}{0.644}
  & \ctgAU{F4FAF6}{142E26}{0.685}{0.691}
  & \ctgAU{D8EEDF}{142E26}{0.668}{0.688}
  & \ctgAU{FCF5F4}{142E26}{0.688}{0.681}
  & \ctgAU{DFF1E5}{142E26}{0.691}{0.708} \\
Neonatal sepsis or pneumonia
  & \ctgNA{F6F7F7}{A0A8A8}
  & \ctgNA{F6F7F7}{A0A8A8}
  & \ctgNA{F6F7F7}{A0A8A8}
  & \ctgNA{F6F7F7}{A0A8A8}
  & \ctgAU{8BC29F}{142E26}{0.545}{0.613}
  & \ctgAU{B8DFC5}{142E26}{0.550}{0.588}
  & \ctgAU{D4EBDB}{142E26}{0.572}{0.596}
  & \ctgAU{A0D3B1}{142E26}{0.565}{0.617} \\
Neonatal anemia
  & \ctgNA{F6F7F7}{A0A8A8}
  & \ctgNA{F6F7F7}{A0A8A8}
  & \ctgNA{F6F7F7}{A0A8A8}
  & \ctgNA{F6F7F7}{A0A8A8}
  & \ctgNA{F6F7F7}{A0A8A8}
  & \ctgAU{87BF9C}{142E26}{0.822}{0.893}
  & \ctgAU{A2D4B3}{142E26}{0.845}{0.896}
  & \ctgAU{EFF8F2}{142E26}{0.906}{0.915} \\
\multicolumn{4}{@{}l}{\textbf{Regression $\cdot$ MAE}} & \multicolumn{5}{r@{}}{MAE reduction\enspace $-0.002$\,\includegraphics[width=27pt,height=3pt]{tables/gain-scale.pdf}\,$+0.002$} \\
Umbilical arterial pH
  & \ctgPH{307D53}{FFFFFF}{0.07135}{0.06942}
  & \ctgPH{A8D8B7}{142E26}{0.07099}{0.07032}
  & \ctgPH{A0D2B1}{142E26}{0.06898}{0.06823}
  & \ctgPH{D5ECDD}{142E26}{0.06847}{0.06815}
  & \ctgPH{F8E6E5}{142E26}{0.06797}{0.06819}
  & \ctgPH{D7EDDE}{142E26}{0.06754}{0.06723}
  & \ctgPH{E5F3EA}{142E26}{0.06694}{0.06674}
  & \ctgPH{EFC4C1}{142E26}{0.06749}{0.06800} \\
Umbilical venous pH
  & \ctgPH{448D64}{FFFFFF}{0.05913}{0.05742}
  & \ctgPH{F9E7E6}{142E26}{0.05724}{0.05745}
  & \ctgPH{7BB792}{142E26}{0.05766}{0.05653}
  & \ctgPH{F6FBF7}{142E26}{0.05676}{0.05668}
  & \ctgPH{F4FAF6}{142E26}{0.05602}{0.05593}
  & \ctgPH{FDF6F6}{142E26}{0.05539}{0.05547}
  & \ctgPH{F6DDDC}{142E26}{0.05532}{0.05561}
  & \ctgPH{FBF2F1}{142E26}{0.05533}{0.05545} \\
\hline
\end{tabular}}
\endgroup
\end{table*}

Table~\ref{tab:internal} summarizes the internal results for 13 tasks at different label counts. All results are means across nine runs, with three random draws of the training data and three training seeds. For a 1-min Apgar score below 7, the mean AUROC of CTG-FM was at least as high as that of the model trained from scratch at every label count, with larger gains when fewer labels were available. With 100 and 250 labels, AUROC increased by approximately 0.04. With 1,000 and 2,000 labels, the gain was approximately 0.025. With 10,000 labels and with all 21,595, the two models performed similarly.

A 5-min Apgar score below 7 was less common, with only 245 positive cases among 21,607 training records. At this rate, 500 recordings would be expected to include only about six positive cases. Comparisons therefore started at 1,000 records, with 11 positive cases in each training sample. The pretrained model had a higher AUROC at all four label counts from 1,000 to 10,000, with gains ranging from 0.017 to 0.035. With all labels, the model trained from scratch had a higher AUROC (0.685) than the pretrained model (0.667), a finding that warrants further interpretation. A 10-min Apgar score below 7 was even rarer, with only 62 positive cases in the entire training set (\(<0.287\%\)). Comparisons started at 5,000 labels, and CTG-FM performed worse than training from scratch at every label count. The test set contained only 12 positive cases. With AUROCs close to 0.5, these results should be interpreted with caution.

Two outcome definitions were used to predict low cord blood pH. The first used only umbilical arterial pH, with a value below 7.0 classified as positive. With 1,000 labels, each training sample contained only ten positive cases. The AUROC was close to chance for the model trained from scratch (0.477) and reached 0.608 for CTG-FM, a difference of +0.131 (95\% CI 0.052 to 0.205). All nine paired runs showed an improvement. From 2,000 labels to the full training set, the AUROC of CTG-FM remained between 0.641 and 0.650, while the model trained from scratch varied more widely (0.576--0.626). The second definition used umbilical arterial pH when available and umbilical venous pH otherwise, with the same threshold of 7.0. With 2,000 labels, pretraining increased AUROC from 0.586 to 0.658. The gap narrowed as the number of labels increased. With all labels, the two models performed similarly (0.637 from scratch and 0.635 with CTG-FM).

For mode of delivery and the registry outcomes, performance changed differently across tasks as the number of labels increased. CTG showed high discrimination for both mode of delivery and neonatal anemia, with AUROCs above 0.8. This is consistent with the physiology and the main clinical use of CTG. For mode of delivery, the two models performed similarly at all four label counts from 2,000 to the full set, with differences in mean AUROC of 0.002--0.012. For shoulder dystocia, training from scratch yielded a slightly higher AUROC with 1,000 labels (0.672 versus 0.663). CTG-FM improved steadily with more labels, whereas the model trained from scratch appeared to plateau and then declined noticeably with all labels, leaving its final AUROC 0.065 below that of CTG-FM. For respiratory support or resuscitation, the two models performed similarly with 500 records and both improved steadily as the sample size increased. CTG-FM had the higher AUROC at every label count, with a difference of 0.033 when all labels were used.

Of the three remaining neonatal registry outcomes, treatment for hypoglycemia showed little apparent discrimination with 500 labels. The model trained from scratch had a higher AUROC than CTG-FM (0.539 versus 0.493), but both scores were close to 0.5. The models performed more similarly as the sample size increased, with CTG-FM ahead by 0.017 with all labels. For neonatal sepsis or pneumonia, CTG-FM performed better at every label count, with gains ranging from 0.023 to 0.067. For neonatal anemia, the gain decreased as the number of labels increased, from 0.071 with 5,000 labels to 0.051 with 10,000 and 0.009 with all labels.

The last two rows of Table~\ref{tab:internal} compare prediction errors for continuous umbilical arterial and venous pH. With only 100 labels, pretraining reduced MAE by approximately 0.002 for both tasks. As the number of labels increased, the errors of the two models converged. The final difference in MAE was less than 0.001 for each task.

\subsection{Birth Outcome Prediction in CTU-UHB}

\begin{figure*}[!t]
\centering
\includegraphics[width=.95\textwidth]{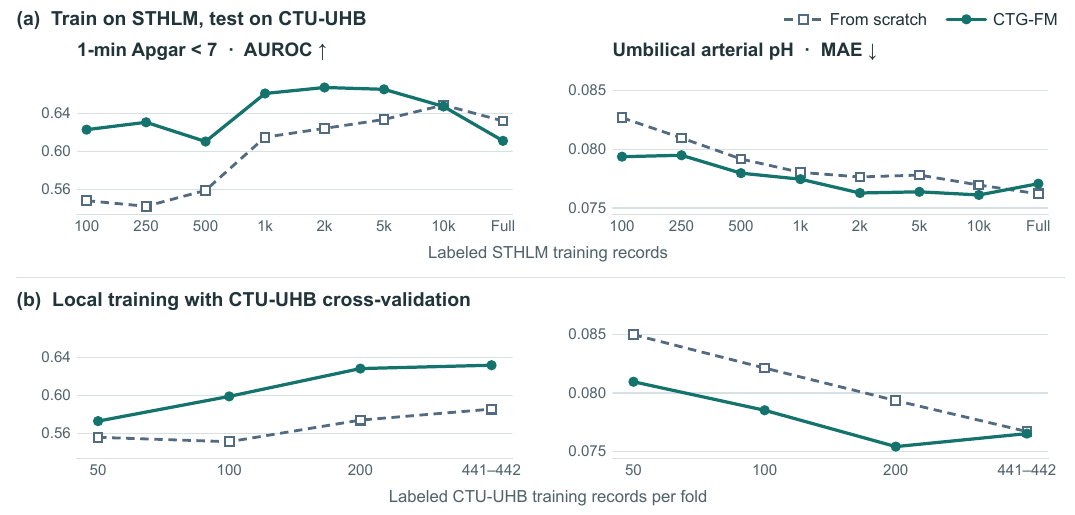}
\caption{Prediction of low 1-min Apgar scores and umbilical arterial pH in CTU-UHB. (a) Direct external testing in CTU-UHB after training on STHLM labels. (b) Local fine-tuning of CTG-FM versus training from scratch on the same CTU-UHB labels in fivefold cross-validation.}
\label{fig:ctu}
\end{figure*}

Two approaches were used to assess the effect of CTG-FM on birth outcome prediction in CTU-UHB. In the first, the models were trained using STHLM labels alone, and the entire CTU-UHB dataset served as the external test set. As shown in Fig.~\ref{fig:ctu}(a), fine-tuning CTG-FM on only 100 and 250 STHLM recordings yielded AUROCs of 0.623 and 0.631, respectively, for a 1-min Apgar score below 7. The corresponding models trained from scratch achieved 0.548 and 0.542. Training from scratch generally improved with more labels, reaching its highest AUROC (0.649) with 10,000 records. CTG-FM reached 0.661 with 1,000 records and performed similarly with 2,000 and 5,000 (0.668 and 0.666). All three values exceeded the best result from scratch at any label count. As the number of STHLM labels increased further, internal AUROC continued to improve, but CTG-FM's AUROC on CTU-UHB fell to 0.648 with 10,000 labels and to 0.611 with all labels. For umbilical arterial pH, the reduction in error with pretraining was also more pronounced with fewer labels. With 100 labels, MAE was 0.0794 for CTG-FM and 0.0827 for training from scratch. With all labels, the values were similar at 0.0771 and 0.0762, respectively. This pattern was similar to the internal results for umbilical arterial pH in Table~\ref{tab:internal}.

The second approach used CTU-UHB labels in fivefold cross-validation. In each fold, the two models were trained on the same labeled records and evaluated on the records held out for that fold. As shown in Fig.~\ref{fig:ctu}(b), CTG-FM had a higher mean AUROC for a 1-min Apgar score below 7 at all four label counts. The gain was 0.017 with 50 labels per fold and approximately 0.05 with 100, 200, or all 441--442 labels. With just 200 labels, CTG-FM achieved an AUROC of 0.628, exceeding the 0.585 achieved with all labels from scratch. The difference was +0.043 (95\% CI 0.006 to 0.079). For umbilical arterial pH, the MAE of CTG-FM was approximately 0.004 lower than that of the model trained from scratch with 50--200 labels per fold. With all 441--442 labels, the two models had nearly identical MAEs of 0.07654 and 0.07671, respectively.

\subsection{Fetal Heart Rate Deceleration Localization Across Cohorts}

\begin{figure*}[!t]
\centering
\includegraphics[width=.97\textwidth]{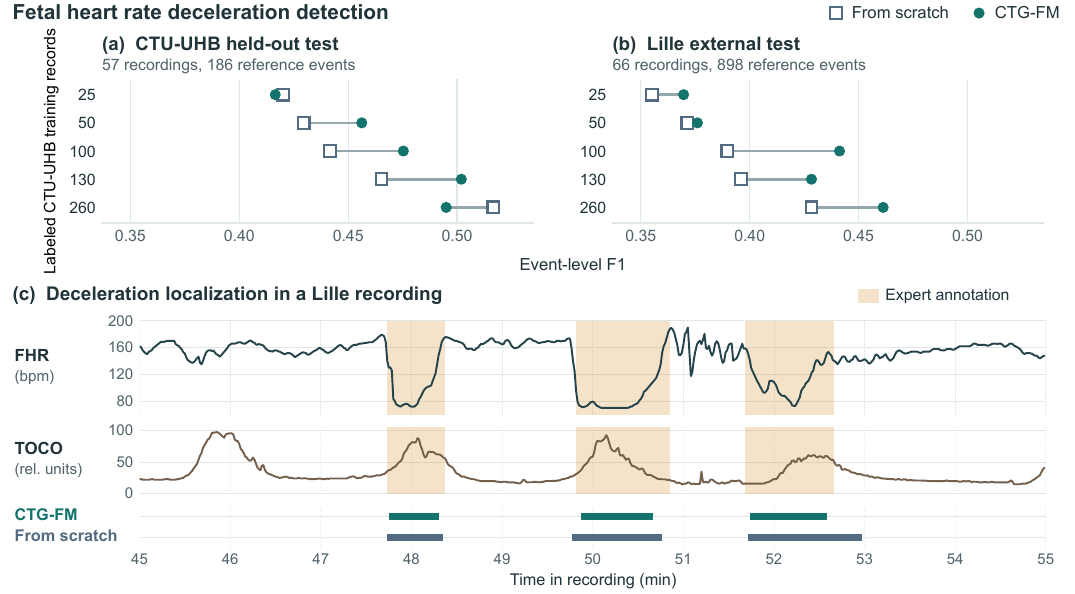}
\caption{Fetal heart rate deceleration localization after training on CTU-UHB annotations. Mean event-level F1 in (a) the CTU-UHB held-out set and (b) the independent Lille cohort. (c) Fetal heart rate (FHR) and uterine activity (TOCO) over 10 min of a Lille recording. Gold shading marks expert-annotated decelerations on both traces. The two tracks below show the intervals detected by CTG-FM and by the model trained from scratch on the same time axis. The example uses a separate paired rerun on the same 130 CTU-UHB training records. Detection thresholds were set in CTU-UHB before testing in Lille.}
\label{fig:lille}
\end{figure*}

Both models learned to locate fetal heart rate decelerations from expert annotations in CTU-UHB. Event-level F1 was compared on 57 held-out CTU-UHB recordings (Fig.~\ref{fig:lille}(a)). The two models performed similarly with 25 training records. With 50, 100, and 130 records, CTG-FM exceeded the model trained from scratch by 0.027, 0.034, and 0.037 in F1, respectively. As the number of training records increased from 130 to all 260, F1 rose from 0.465 to 0.517 for training from scratch, while F1 for CTG-FM fell slightly from 0.502 to 0.495. With all training records, the difference in F1 between CTG-FM and training from scratch was \(-0.022\) (95\% CI \(-0.050\) to 0.008).

When the models trained in CTU-UHB and their selected detection thresholds were applied directly to the 66 Lille recordings, CTG-FM had a higher mean F1 than the model trained from scratch at all five training sizes (Fig.~\ref{fig:lille}(b)). With 100 labeled CTU-UHB records, pretraining increased F1 from 0.390 to 0.441, with gains in all nine paired runs. With all 260 labeled records, F1 was 0.461 for CTG-FM and 0.428 for training from scratch. Even with the number of CTG-FM training records reduced to 130, F1 on Lille remained close to that of the model trained from scratch on 260 records (both 0.428, paired difference \(<0.001\), 95\% CI \(-0.018\) to 0.018).

In the Lille excerpt in Fig.~\ref{fig:lille}(c), both models trained on the same 130 CTU-UHB recordings detected all three expert-annotated decelerations. For the third event, CTG-FM marked the end 5~s before the expert mark and the model trained from scratch marked it 18~s after.

\section{Discussion}
\label{sec:discussion}
CTG-FM was developed so that research teams with few labeled recordings could draw on CTG waveforms from a large clinical cohort. The first set of experiments examined the value of pretraining for predicting different birth outcomes across 13 STHLM tasks. The second compared direct transfer to CTU-UHB with fine-tuning on local labels. The third examined whether the same pretrained encoder could also localize fetal heart rate decelerations. Across the three experiments, CTG-FM generally improved performance across tasks. The size of the benefit varied by task and was greatest when labels were limited.

Prediction of a low 1-min Apgar score in STHLM illustrates this pattern most clearly. With only 100 or 250 labels, pretraining increased AUROC by about 0.04. Once all of the more than 20,000 labels were used, the two models performed similarly. One plausible explanation is that pretraining lets the model use waveform features it has already learned, while the model trained from scratch gradually learns features relevant to the outcome as more labels become available. For rare outcomes, the number of positive training cases also matters. For example, a pretraining gain was already evident with 1,000 labels for umbilical arterial pH below 7.0. For a low 10-min Apgar score, even the full training set contained only 62 positive cases, making the size of any improvement difficult to estimate reliably. Planning the labeling effort for a new task therefore requires considering both the total number of recordings and how many cases of the outcome they include.

In CTU-UHB, prediction also depended on which cohort supplied the labels. Increasing the number of STHLM fine-tuning labels from 5,000 to the full set further improved CTG-FM's performance for low 1-min Apgar within STHLM, while its direct-transfer AUROC fell from 0.666 to 0.611. This pattern suggests that further fine-tuning may have led the model to overfit characteristics of the STHLM cohort. With labels from CTU-UHB itself, CTG-FM achieved an AUROC of 0.628 after fine-tuning on only 200 recordings, exceeding the 0.585 achieved by training from scratch on all 441--442 recordings per fold. For teams working in this area, even a few hundred local labels are worth using to adapt the model. The benefit still depended on the outcome. With all local labels, pretraining continued to improve low Apgar prediction, while prediction errors for umbilical arterial pH were similar to those obtained from scratch.

Deceleration localization is closer to the everyday role of CTG monitoring and gives the label savings a practical meaning. Apgar scores and pH can be obtained from birth records. Building a deceleration dataset requires experts to read each tracing and mark the start and end of every deceleration. On CTU-UHB, the main benefits of pretraining were seen with 50--130 training recordings. With all 260, the model trained from scratch had a slightly higher F1. When the same models and detection thresholds were applied directly to Lille, fine-tuning on 130 CTU-UHB recordings and training from scratch on 260 yielded similar F1 scores, both 0.428. Both groups used the same additional recordings to determine the thresholds. The saving therefore applied specifically to training annotations. The result also shows that features learned from STHLM tracings can be used to localize decelerations at another hospital.

Performance on birth outcome prediction should also be interpreted in light of what CTG measures. Changes in FHR and their timing relative to contractions are used clinically to assess how the fetus responds to labor. The Apgar score describes the newborn's condition after birth and is also influenced by gestational age, maternal medication, and resuscitation. In STHLM, the interval between the last available tracing and birth varied across deliveries. Even if a model improves at recognizing waveform features, the tracing alone can explain only some of the variation in birth outcomes. Chiou \textit{et al.} reported an AUROC of 0.69 for predicting low Apgar from FHR and uterine contractions on CTU-UHB. In the present study, CTG-FM achieved an AUROC of 0.632 after fine-tuning with all local labels. The studies used different training and evaluation protocols, but both found limited discrimination for low Apgar using CTG alone. Combining CTG-FM waveform features with gestational age, maternal history, and information on labor available at the time of prediction could provide a fuller clinical context for birth outcome prediction.~\cite{nice,chiou,apgar}

The CTG-FM encoder consists of convolutional layers and three Transformer layers, with approximately 263,000 parameters. The same encoder can use an entire recording to predict birth outcomes or retain temporal information to localize waveform events. Its simple architecture and small parameter count make it easy for other teams to reproduce and fine-tune for their own tasks. For teams with limited annotation resources, starting from an existing CTG representation offers a practical way to focus expert time and clinical labeling on the monitoring or prediction task of greatest local interest.

\section{Conclusion}
\label{sec:conclusion}
CTG-FM was developed through self-supervised pretraining on intrapartum CTG waveforms from STHLM. Across the 13 STHLM tasks, pretraining was generally beneficial, although its effect varied by task. For low 1-min Apgar scores and continuous cord blood pH, the gains were more pronounced when labels were scarce. With all available labels, the two models performed similarly. In CTU-UHB, CTG-FM fine-tuned on only 200 local labels achieved better discrimination for low 1-min Apgar than the same architecture trained from scratch on all 441--442 labels per fold. For deceleration localization, fine-tuning on 130 CTU-UHB recordings and training from scratch on 260 yielded similar F1 scores in the independent Lille cohort. Overall, CTG-FM can transfer waveform features learned from a large cohort to new cohorts and tasks, helping research teams with limited labels study birth outcome prediction and deceleration localization with fewer training annotations.

\end{document}